\documentclass[aps,prl,twocolumn,superscriptaddress,nofootinbib,floatfix]{revtex4-2}
\usepackage{amsmath,amssymb,graphicx,bm,xcolor}
\usepackage[colorlinks=true,linkcolor=blue!50!black,citecolor=blue!50!black,urlcolor=blue!50!black]{hyperref}
\usepackage{xspace}
\newcommand{\MLnLevels}{88}
\newcommand{\RsevenScaleLevExpK}{0.72}
\newcommand{\RsevenScaleLevExpD}{1.73}
\newcommand{\RvAtomSP}{5.5}
\newcommand{\RvChNats}{8,\,16,\,32}
\newcommand{\RvChNatMax}{32}
\newcommand{\RvChKtenAll}{$7.8\times10^{-5}$}
\newcommand{\RvChKfourInf}{$3.4\times10^{-7}$}
\newcommand{\RvChKfourDens}{$4.1\times10^{-4}$}
\newcommand{\RvChAllNlevMax}{128}
\newcommand{\RvMorWtwoRatioOne}{62}
\newcommand{\RvMorWtwoRatioThirtyTwo}{351}
\newcommand{\RvChAllExpFk}{1.2}
\newcommand{\RvChAllExpDav}{2.9}
\newcommand{\RvNwDperpMeV}{23.1}
\newcommand{\RvNwDperpAu}{$8.5\times10^{-4}$}
\newcommand{\RvNwWinTwohundred}{200}
\newcommand{\RvNwKtightTwohundred}{10}
\newcommand{\RvNwErrTwohundredPerp}{$2.1\times10^{-6}$}
\newcommand{\RvNwOneFoundTwohundred}{117/200}
\newcommand{\RvNwDensTwohundred}{$2.9\times10^{-5}$}
\newcommand{\RvNwInfTwohundred}{$1.3\times10^{-11}$}
\newcommand{\RvNwOneDensTwohundred}{$0.59$}
\newcommand{\RvMorScChiDist}{$1.1\times10^{-5}$}
\newcommand{\RvMorScCmeDist}{$1.0\times10^{-3}$}
\newcommand{\RvNwExpFk}{0.03}
\newcommand{\RvNwExpDav}{1.5}
\newcommand{\RvMorScMaxErr}{$3.2\times10^{-5}$}
\newcommand{\RpNwRatioTwohundred}{140}
\newcommand{\RpNwExpFk}{0.35}
\newcommand{\RpNwExpDav}{1.6}
\newcommand{\RpChAllRatioThirtyTwo}{52}
\newcommand{\RpChAllExpFk}{1.4}
\newcommand{\RpChAllExpDav}{2.9}
\newcommand{\RpMorExpFk}{0.61}
\newcommand{\RpMorExpDav}{1.92}
\renewcommand{\RvNwExpFk}{0.04}
\renewcommand{\RvNwExpDav}{1.4}
\newcommand{\dd}{\mathrm{d}}
\newcommand{\Hperp}{H_{\perp}}
\newcommand{\vphi}{\varphi}
\newcommand{\Ead}{E_{\rm ad}}
\DeclareRobustCommand{\CME}[1]{CME\nobreakdash-#1}

\begin{document}

\title{Conditional-mode expansion: Many three-dimensional eigenstates from two-dimensional cross sections}

\author{Attila Cangi}
\email{a.cangi@hzdr.de}
\affiliation{Center for Advanced Systems Understanding (CASUS), 02826 G\"orlitz, Germany}
\affiliation{Helmholtz-Zentrum Dresden-Rossendorf (HZDR), 01328 Dresden, Germany}

\date{\today}

\begin{abstract}
Computing many eigenstates of a three-dimensional confining potential is central to the design of quantum devices,
such as gate-defined nanowire qubits, donors in silicon, and electrons trapped above helium, and to
electronic-structure theory, which needs many orbitals of one effective potential. Iterative eigensolvers pay three-dimensional work for each of these states, although the
states often share their cross sections and differ mainly in their motion along one axis. We exploit this with the
conditional-mode expansion (CME), which expands each state in the eigenmodes of the two-dimensional cross section,
computes these modes once per slice, and reuses them for many levels. Keeping all couplings between the modes, the CME
requires neither a separable potential nor a heavy longitudinal mass and yields variational levels, wave functions,
and densities, with ground-state error bounds that need no full-grid solve. For a stretching Morse system, a
 nanowire, and an atomic chain, it returns many levels up to two orders
of magnitude faster than a converged Davidson solver. Because its cost hardly grows with the number of levels, the
speed-up increases as more levels are needed. A uniform semiclassical variant moreover yields a three-dimensional wave function
that, unlike WKB, remains finite at the turning points.
\end{abstract}

\maketitle

\paragraph*{Motivation.}
Quantum devices such as gate-defined quantum dots in semiconductor nanowires~\cite{Woods20,NadjPerge10,Dvir23}, donors
in silicon~\cite{Faulkner69,Greenland10}, and electrons trapped above helium or solid neon~\cite{Platzman99,Zhou22}
operate on the low-lying levels of engineered confining potentials. The levels above the qubit states matter as well,
because the orbital spacing sets how well the qubit is isolated and how strongly spin--orbit coupling lets an electric
field drive it~\cite{NadjPerge10}. Device design therefore requires many eigenstates of a non-separable
three-dimensional potential, at every point of a gate-voltage sweep. Ultracold atoms in elongated traps face the same
problem, because their confinement, like that of a nanowire, is tight across the trap and loose along it. The tight
transverse confinement splits the spectrum into subbands. The gas behaves one-dimensionally only while its thermal and
interaction energies stay below the first transverse excitation~\cite{Ketterle96,Gorlitz01}, and excited transverse
modes shape the interactions through confinement-induced resonances, which occur when a bound state of an excited
transverse mode reaches the scattering threshold~\cite{Olshanii98,Haller10}. A trap whose confinement varies along its
axis therefore requires many coupled transverse and longitudinal levels. Kohn--Sham density functional
theory faces the same problem on a larger scale, since every self-consistent cycle recomputes the orbitals of one
effective potential for $N_e$ electrons~\cite{KohnSham65,SaadChelikowskyShontz10}. Because these orbitals must stay
orthogonal, the cost grows as the cube of $N_e$, which drives the search for
linear-scaling~\cite{Goedecker99,BowlerMiyazaki12} and orbital-free~\cite{Mi23} methods. In all of these cases, one
needs not just one eigenstate of the three-dimensional Schr\"odinger equation,
\begin{equation}
H\psi_n(\mathbf r)=E_n\psi_n(\mathbf r),\qquad H=-\tfrac12\nabla^2+V(\mathbf r),
\label{eq:stationary}
\end{equation}
in units $\hbar=m=1$, but many of them. Iterative eigensolvers refine a block of $N_{\rm lev}$ vectors on a
grid of $N$ points simultaneously~\cite{Davidson75}. Each vector requires three-dimensional work, and keeping the block
orthogonal costs $O(NN_{\rm lev}^2)$, so the work per level grows with the number of levels. Polynomial filtering and
spectrum slicing~\cite{ZhouSaad06,LiXiErlandsonSaad19} reduce the number of iterations but not this structure. In
many such systems, however, the levels share their cross sections and differ mainly in their motion along one axis. A
solver that computes the cross sections only once could therefore deliver all of them, at every gate setting or
self-consistent cycle, at a cost that grows far more slowly with the number of levels.

\begin{figure}[t]
\includegraphics[width=\columnwidth]{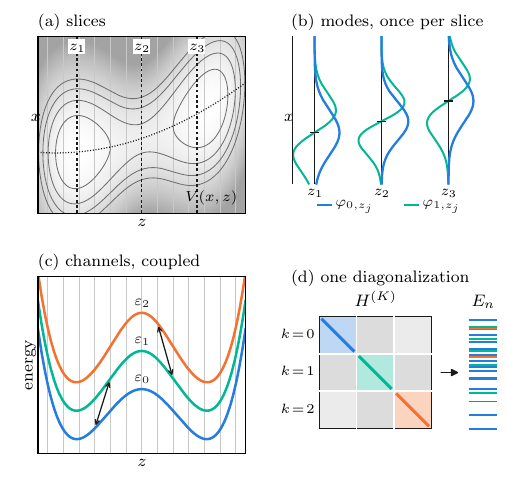}
\caption{Conditional-mode expansion for one transverse coordinate $x$. (a)~A bent double valley $V(x,z)$ (dotted
line: valley axis), cut into slices at $z_j$. (b)~The lowest conditional modes $\vphi_{k,z_j}(x)$ of
Eq.~\eqref{eq:modes}, computed once per slice (shown for $z_1$ to $z_3$), follow the valley. (c)~The slice energies
$\varepsilon_k(z)$ form channels, coupled by mode overlaps between neighboring slices (arrows). (d)~One
diagonalization of $H^{(K)}$ [Eq.~\eqref{eq:Kmode}] returns all levels, colored by mode. \CME{1} keeps only $k=0$
and returns the blue levels.}
\label{fig:method}
\end{figure}

\paragraph*{Main result.}
The conditional-mode expansion (CME) proposed here is such a solver. Much like an adiabatic-channel expansion of
molecular vibrations~\cite{Bacic86}, it singles out one coordinate $z$ and expands every state in conditional modes,
i.e., the lowest $K$ eigenmodes $\vphi_{k,z}(x,y)$ of the two-dimensional cross section at fixed $z$, weighted by
longitudinal amplitudes $\chi_k(z)$: $\Psi=\sum_{k<K}\chi_k(z)\,\vphi_{k,z}(x,y)$. The modes are computed once per
slice, and a single diagonalization of $H$ in their span returns every level that the modes can hold
(Fig.~\ref{fig:method}). Since all couplings between the modes, including the derivative couplings, are kept, neither
a separable potential nor a heavy longitudinal mass is assumed, and every level is a variational upper bound that
decreases with $K$. The CME is thus a general many-level eigensolver for three-dimensional potentials, with four
advances. First, because the slice modes serve all levels, its cost is nearly independent of the number of levels. The speed-up over a Davidson solver converged on the same grid therefore grows with the number of levels. For a molecular model, a quantum device, and an atomic
chain, it rises from a factor of a few for the fewest levels to as much as \RvMorWtwoRatioThirtyTwo\ on 32 cores for the most, and the scaling predicts still larger gains for more levels. Second, the ground state comes with two-sided energy bounds and an infidelity bound that need no
full-grid solve. Third, the CME yields three-dimensional densities with an error controlled by $K$. Fourth, it yields
a three-dimensional semiclassical wave function that remains finite at the turning points.

\paragraph*{Formalism.}
Let $z$ denote the longitudinal axis and $(x,y)$ the cross section. Measuring masses in units of the transverse mass
and introducing a longitudinal mass $M$ ($M=1$ unless stated otherwise), we write the single-particle Hamiltonian as
\begin{equation}
\begin{aligned}
H&=-\frac{1}{2M}\partial_z^2+\Hperp(z),\\
\Hperp(z)&=-\tfrac12\big(\partial_x^2+\partial_y^2\big)+V(x,y,z),
\end{aligned}
\label{eq:H}
\end{equation}
We write the ground state exactly as the product of a
marginal amplitude and a normalized conditional amplitude,
\begin{equation}
\Psi(x,y,z)=\chi(z)\,\vphi_z(x,y),
\label{eq:cad}
\end{equation}
with $\int|\vphi_z|^2\,\dd x\,\dd y=1$ at every $z$ and $\int\chi^2\,\dd z=1$, so that $\chi^2$ is the exact longitudinal density and $\vphi_z$ the cross section. This is Hunter's
factorization~\cite{Hunter75}, on which the exact factorization
of the electron-nuclear wave function builds~\cite{Abedi10,Cederbaum13,Gidopoulos14,Schurger26,SangiogoGil24}. Choosing both factors real fixes the gauge up
to a sign and gives $\langle\vphi_z|\partial_z\vphi_z\rangle=0$, which removes the cross term of the kinetic energy.
With primes denoting $\dd/\dd z$, the energy is
\begin{equation}
E=\int\!\dd z\,\Big[\frac{1}{2M}\chi'^2+\chi^2\varepsilon(z)+\chi^2\tfrac12G(z)\Big],
\label{eq:energy}
\end{equation}
where $\varepsilon(z)=\langle\vphi_z|\Hperp(z)|\vphi_z\rangle$ is the energy of a particle held in the slice at $z$,
and $\tfrac12G$, with $G(z)=\|\partial_z\vphi_z\|^2/M\ge0$, is the kinetic cost of changing the cross section. Requiring Eq.~\eqref{eq:energy} to be stationary under independent variations of the two
factors yields two exact coupled equations,
\begin{equation}
\Big[-\frac{1}{2M}\frac{\dd^2}{\dd z^2}+u(z)\Big]\chi=E\chi,\qquad u=\varepsilon+\tfrac12G,
\label{eq:marg}
\end{equation}
\begin{equation}
\Big[\Hperp(z)-\frac{1}{2M}\partial_z^2-\frac{1}{M}\frac{\chi'(z)}{\chi(z)}\partial_z\Big]\vphi_z
=\lambda(z)\,\vphi_z ,
\label{eq:cond}
\end{equation}
where the Lagrange multiplier $\lambda$ of the normalization of $\vphi_z$ equals $u$, as projecting Eq.~\eqref{eq:cond} onto $\vphi_z$ shows, so that Eq.~\eqref{eq:marg} is a one-dimensional Schr\"odinger equation in the effective potential $u$. Equation~\eqref{eq:cond} shows that the cross section is not the transverse
ground state: it carries longitudinal kinetic energy of its own and is drifted by the term $(\chi'/\chi)\partial_z$, which reflects how the longitudinal density $\chi^2$ changes along $z$. For the ground state, the two equations are equivalent to $H\Psi=E\Psi$ and therefore as hard to
solve as the three-dimensional problem.

\paragraph*{Approximations.}
To turn this exact, but equally hard, formulation into a practical method, we approximate the conditional
equation~\eqref{eq:cond}. Its two $\partial_z$ terms are what make it hard: they couple neighboring slices and tie the
cross section to the marginal. Moreover, a single conditional amplitude is exact only for the ground state. We
therefore replace it by a ladder of \emph{conditional modes} within the single-particle problem, i.e., $z$ against the transverse
plane. These are the eigenstates of the cross section at fixed $z$,
\begin{equation}
\Hperp(z)\,\vphi_{k,z}=\varepsilon_k(z)\,\vphi_{k,z},\qquad k=0,1,\dots,
\label{eq:modes}
\end{equation}
Unlike a single amplitude, this ladder also carries excited
states and transverse excitations, and each mode is a two-dimensional problem on its own slice. From these modes we
build three approximations, which differ in how many modes they keep and in how they solve for the marginal.

\emph{\CME{1}.} Keeping a single mode, $\Psi=\chi(z)\,\vphi_{0,z}$, we neglect the two $\partial_z$ terms of
Eq.~\eqref{eq:cond}, namely the longitudinal kinetic and the drift terms, which turns Eq.~\eqref{eq:cond} into
Eq.~\eqref{eq:modes} with $k=0$. Then Eq.~\eqref{eq:marg} holds with $u=\varepsilon_0+\tfrac12G$, where $G$ is
evaluated from $\vphi_{0,z}$. Its lowest eigenvalue is $E_{\rm CME}$, with marginal $\chi_{\rm CME}$ and state $\Psi_{\rm CME}=\chi_{\rm CME}\vphi_{0,z}$. Its higher
eigenvalues are the levels without transverse excitation, whereas levels with a transverse node are missed
[Fig.~\ref{fig:method}(d)]. This is the adiabatic approximation with its diagonal correction. Dropping $\tfrac12G$ yields the adiabatic value $\Ead$.

\emph{\CME{K}.} Keeping $K$ modes, $\Psi=\sum_{k<K}\chi_k(z)\,\vphi_{k,z}$, and projecting $H\Psi=E\Psi$ onto each
mode yields $K$ coupled marginal equations,
\begin{equation}
\Big[-\frac{1}{2M}\frac{\dd^2}{\dd z^2}+\varepsilon_k\Big]\chi_k-\sum_{k'}\Big[\frac{A_{kk'}}{M}\frac{\dd}{\dd z}
+\frac{B_{kk'}}{2M}\Big]\chi_{k'}=E\chi_k ,
\label{eq:coupled}
\end{equation}
with the derivative couplings $A_{kk'}=\langle\vphi_{k,z}|\partial_z\vphi_{k',z}\rangle$ and
$B_{kk'}=\langle\vphi_{k,z}|\partial_z^2\vphi_{k',z}\rangle$, which transfer amplitude between modes as the cross
section changes. For $K=1$, $A_{00}=0$ and $-B_{00}=MG$, and Eq.~\eqref{eq:coupled} reduces to Eq.~\eqref{eq:marg}.
On a sine grid with nodes $z_j$, the couplings need not be formed explicitly: in the basis $\vphi_{k,z_j}$, labeled
by slice $j$ and mode $k$, Eq.~\eqref{eq:coupled} becomes
\begin{equation}
H^{(K)}_{(jk),(j'k')}=T^{z}_{jj'}\langle\vphi_{k,z_j}|\vphi_{k',z_{j'}}\rangle+\delta_{jj'}\delta_{kk'}\,\varepsilon_k(z_j),
\label{eq:Kmode}
\end{equation}
where $T^z$ is the exact sine-grid matrix of $-\tfrac{1}{2M}\partial_z^2$, so that the overlaps of modes on different
slices carry $A$ and $B$. A single diagonalization of this $KN_z\times KN_z$ matrix returns every level with fewer
than $K$ transverse quanta, each a variational upper bound that decreases with $K$. In practice, we raise $K$ over complete shells of the
slice spectrum and stop once two consecutive steps change no level of the window by more than a set tolerance, and
the cost of \CME{K} includes every $K$ tried.

\emph{\CME{SC}.} Keeping the \CME{1} cross section, we replace the exact solution of Eq.~\eqref{eq:marg} by a
uniform semiclassical one,
\begin{equation}
\Psi_{\rm sc}=\chi_W(z)\,\vphi_{0,z}(x,y),\qquad \chi_W\propto(\zeta')^{-1/2}D_0(\sqrt2\,\zeta),
\label{eq:sc_state}
\end{equation}
built well by well from the harmonic (Weber) comparison equation~\cite{MillerGood53,BerryMount72}, where $D_0$ is the
parabolic-cylinder function and $\zeta(z)$ maps the turning points of the well to $\zeta=\pm1$ (Sec.~S3.2
of~\cite{SM}\nocite{Weinstein34,Bazley60,BazleyFox61,Epstein68,Light85}). Unlike the primitive WKB amplitude $|E-u|^{-1/4}$, the prefactor remains finite at the turning
points~\cite{Langer37,MillerGood53,Miller68,BerryMount72}. For two wells separated by a barrier, $\chi_W$ is the
normalized even sum of the two well states, each continued through the barrier. Only the longitudinal motion is
treated semiclassically, which avoids the caustics on which semiclassical wave functions fail in more than one
dimension~\cite{VanVleck28,Keller58,MaslovFedoriuk81,Gutzwiller71,Bogomolny92,Heller81,Klauder86,ZorKay96}.

The ground state of \CME{1} comes with bounds that need no full-grid solve. Its energy lies between the adiabatic
value~\cite{Brattsev65,Epstein66} and its own, and the Eckart--Weinberger inequality~\cite{Eckart30,Weinberger60}
turns this bracket into a bound on the state,
\begin{equation}
\begin{gathered}
\Ead\le E_0\le E_{\rm CME},\\
1-|\langle\Psi_{\rm CME}|\Psi_0\rangle|^2\le\frac{E_{\rm CME}-\Ead}{L_2-\Ead},
\end{gathered}
\label{eq:state}
\end{equation}
where $L_2>E_{\rm CME}$ is a lower bound to the next level of the ground state's symmetry (Sec.~S1 of~\cite{SM}).

\paragraph*{Baseline.}
As a reference, we use the preconditioned Davidson method (DAV)~\cite{Davidson75}, which solves the discretized
three-dimensional problem directly, without any decomposition. A single vector yields one level, while a thick-restart block yields many levels. Once converged to a residual $\|(H-E)\Psi\|\le10^{-8}$, DAV is numerically exact on the same grid.

\paragraph*{Model systems.}
We chose three model systems in which the cross section changes shape along $z$, so that $V$ is not separable and \CME{1} is not exact, and for each we compute windows of the lowest levels (atomic units throughout, Sec.~S2 and Fig.~S1 of~\cite{SM}). The stretching Morse
system (MOR) represents molecular vibrations, where separating a slow coordinate from fast ones is a standard
approach~\cite{Miller80,Quack74}. Its heavy coordinate $z$ ($M=256$) moves in a symmetric double well, like a reaction
coordinate, and is coupled to a light Morse bond that stretches and softens toward the barrier, as in a reaction-path
Hamiltonian~\cite{Miller80}. The gate-defined InAs nanowire (NW)~\cite{Woods20,Kammhuber16} represents quantum
devices, as the platform of spin--orbit qubits~\cite{NadjPerge10,NadjPerge12} and Kitaev
chains~\cite{Dvir23,Bordin23}. We describe it in the single-band effective-mass approximation, without spin--orbit
coupling or self-consistent electrostatics, as the confinement problem at the core of device modeling. A side-gate
finger tilts its cross section, and its transverse spacing $\Delta_\perp=\min_z[\varepsilon_1(z)-\varepsilon_0(z)]$,
the smallest gap between the two lowest slice energies, is \RvNwDperpAu\,a.u.\ (\RvNwDperpMeV\,meV) and far exceeds
the longitudinal one, so that the many levels
needed for device design share few slice modes. The atomic chain (CHN) represents electronic structure. Its
$N_{\rm at}=\RvChNats$ Gaussian model atoms along $z$ hold $2N_{\rm at}$ noninteracting electrons in the lowest
$N_{\rm at}$ levels, so that, as in Kohn--Sham
theory~\cite{KohnSham65}, the density is built from many orbitals of one potential, whose number grows with the
size of the system.

\paragraph*{Computational cost.}
All methods solve the same discrete problem, $N=n_\perp^2N_z$ unknowns on $N_z$ slices of $n_\perp^2$ transverse
points, for $N_{\rm lev}$ levels, but they spend their work differently. DAV works on the full grid
with a block of up to $N_{\rm lev}$ vectors, and keeping this block orthogonal makes its cost grow as $O(NN_{\rm lev}^2)$ for many levels. \CME{1} never works on the full grid. It solves $N_z$ independent
two-dimensional slice problems and then a single $N_z\times N_z$ marginal eigenproblem. \CME{K} multiplies the slice
work by $K$ and adds one diagonalization of size $KN_z$. At fixed $K$, its cost is therefore independent of
$N_{\rm lev}$, and its slice stage, which dominates in practice, grows only linearly with $N_z$. \CME{SC} keeps the slice stage and replaces the diagonalization by one quadrature per level.
Since the slices are independent, the slice stage also parallelizes trivially.

\begin{figure}[t]
\includegraphics[width=\columnwidth]{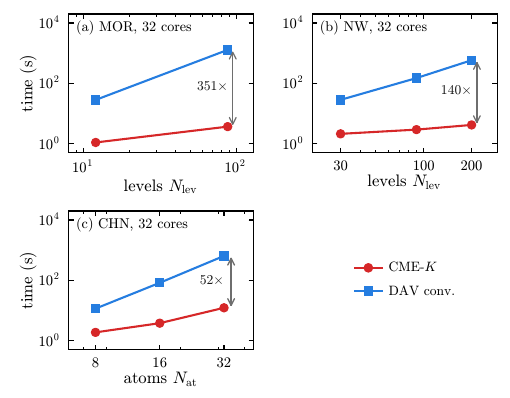}
\caption{Wall time of \CME{K}, including all smaller $K$ that it computes before its stopping rule ends, and of DAV converged to a residual of
$10^{-8}$, versus the number of levels for (a)~MOR and (b)~NW and versus the chain length for (c)~CHN, on 32 cores
of dedicated cluster nodes. Arrows mark the speed-up DAV/\CME{K} at
the largest case.}
\label{fig:cost}
\end{figure}

Figure~\ref{fig:cost} shows the results. In MOR [Fig.~\ref{fig:cost}(a)], the time of \CME{K} grows as
$N_{\rm lev}^{\RsevenScaleLevExpK}$ on one core ($N_{\rm lev}^{\RpMorExpFk}$ on 32 cores) and that of DAV as
$N_{\rm lev}^{\RsevenScaleLevExpD}$ ($N_{\rm lev}^{\RpMorExpDav}$), so that for the
\MLnLevels-level window \CME{K} is \RvMorWtwoRatioOne\ times faster on one core and \RvMorWtwoRatioThirtyTwo\ times
faster on 32 cores. In NW [Fig.~\ref{fig:cost}(b)], the time of \CME{K} grows as
$N_{\rm lev}^{\RvNwExpFk}$ ($N_{\rm lev}^{\RpNwExpFk}$), i.e., it hardly changes on one core, and that of DAV as
$N_{\rm lev}^{\RvNwExpDav}$ ($N_{\rm lev}^{\RpNwExpDav}$), so that \CME{K} is \RpNwRatioTwohundred\ times faster on
32 cores for \RvNwWinTwohundred\ levels. In CHN [Fig.~\ref{fig:cost}(c)],
where both $N_z$ and the number of levels grow with the chain, the time of \CME{K} grows as
$N_{\rm at}^{\RvChAllExpFk}$ ($N_{\rm at}^{\RpChAllExpFk}$) and that of DAV as $N_{\rm at}^{\RvChAllExpDav}$
($N_{\rm at}^{\RpChAllExpDav}$). For $N_{\rm at}=\RvChNatMax$, \CME{K} is \RpChAllRatioThirtyTwo\ times faster on
32 cores for all \RvChAllNlevMax\ levels derived from the atomic s and p states. In all three systems, the computational speed-up grows with the number of levels, as the
formal cost predicts (Sec.~S4 and Table~S2 of~\cite{SM}).

\begin{figure}[t]
\includegraphics[width=\columnwidth]{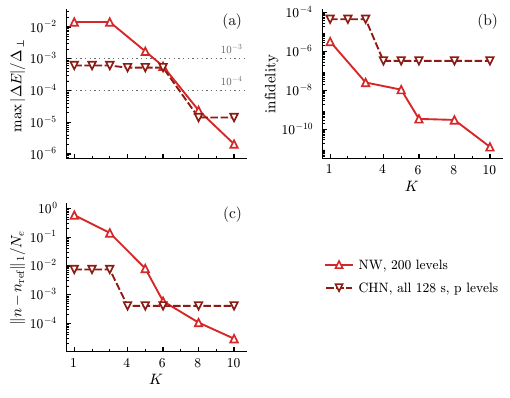}
\caption{Accuracy against DAV on the same grid: eigenvalues, ground-state infidelity, and density error for \CME{1} and
\CME{K} versus $K$ for the largest window of the nanowire (\RvNwWinTwohundred\ levels) and of the
\RvChNatMax-atom chain (all \RvChAllNlevMax\ s and p levels). (a)~Largest eigenvalue error over the window in units of the
transverse spacing $\Delta_\perp$ (for CHN, the atomic 1s--2p gap, \RvAtomSP\,a.u.). Dotted lines mark $10^{-3}$ and $10^{-4}$.
(b)~Ground-state infidelity. (c)~Density error. $K=1$ is \CME{1}.}
\label{fig:acc}
\end{figure}

\paragraph*{Accuracy.}
Figure~\ref{fig:acc} shows how the errors fall with $K$ for the largest windows of NW and CHN, measured against DAV
on the same grid by the eigenvalue error $\max_n|\Delta E_n|$ over the window, where $\Delta E_n=E_n-E_n^{\rm ref}$
compares each returned level $E_n$ with the nearest reference level $E_n^{\rm ref}$ and is given in units of
$\Delta_\perp$ for NW and in a.u.\ for CHN, the ground-state infidelity
$1-|\langle\Psi|\Psi_0\rangle|^2$, and the ground-state density error $\tfrac{1}{N_e}\int|n-n_{\rm ref}|\,\dd^3r$. \CME{1}
misses every level with a transverse node, i.e., \RvNwOneFoundTwohundred\ levels are found in NW and half of the
\RvChAllNlevMax\ levels in CHN, and where these levels are occupied its density is poor, with an error of
\RvNwOneDensTwohundred\ in NW. Adding slice modes lowers all three errors in steps rather than smoothly, which is why
the stopping rule requires two consecutive stable steps. In NW, $K=\RvNwKtightTwohundred$ yields all
\RvNwWinTwohundred\ levels to within \RvNwErrTwohundredPerp\ of $\Delta_\perp$, nearly four orders of magnitude below
\CME{1} (per-level errors in Fig.~S3 of~\cite{SM}), together with a ground-state infidelity of \RvNwInfTwohundred\ and a density error of \RvNwDensTwohundred.
In CHN, $K=4$ already converges the ground state, to an infidelity of \RvChKfourInf\ and a density error of
\RvChKfourDens, and from $K=8$ on, all \RvChAllNlevMax\ s and p levels lie within \RvChKtenAll\,a.u.\ (Sec.~S3 of~\cite{SM}).

\begin{figure}[t]
\includegraphics[width=\columnwidth]{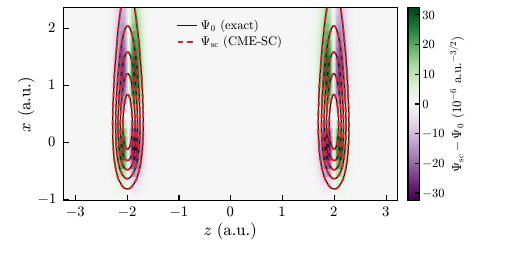}
\caption{Three-dimensional semiclassical wave function of MOR: \CME{SC} versus the exact state. Signed error
$\Psi_{\rm sc}-\Psi_0$ of the ground state (color) in a plane through the $z$ axis, with iso-contours of $\Psi_0$
(black, solid) and $\Psi_{\rm sc}$ (red, dashed). Density along $z$ and level errors: Fig.~S2 of~\cite{SM}.}
\label{fig:sc}
\end{figure}

\paragraph*{Three-dimensional semiclassical wave function.}
Figure~\ref{fig:sc} compares the \CME{SC} ground state of MOR, whose marginal has two wells separated by a barrier, where the bond is stretched, with the exact one. The iso-contours of the two states coincide, and the error stays below
\RvMorScMaxErr\,a.u.$^{-3/2}$ in the whole plane, less than $0.1\%$ of the largest amplitude. Because every slice mode is normalized, the
distance of $\Psi_{\rm sc}$ to the \CME{1} state is exactly $\|\chi_W-\chi_{\rm CME}\|$, so that
$\|\Psi_{\rm sc}-\Psi_0\|\le\|\chi_W-\chi_{\rm CME}\|+\|\Psi_{\rm CME}-\Psi_0\|$, where the phases are chosen such that all overlaps are nonnegative. The first term, the error of the semiclassical
marginal, is only \RvMorScChiDist. The second, which is bounded through Eq.~\eqref{eq:state}, is \RvMorScCmeDist\ and
accounts for nearly all of the error (Sec.~S3.2 of~\cite{SM}).

\paragraph*{Conclusion and Outlook.}
By reusing transverse slice modes, the conditional-mode expansion turns the many-level problem of the three-dimensional Schr\"odinger equation into a single diagonalization of modest size, without requiring a separable potential or a heavy longitudinal mass. Because its cost hardly grows with the number of levels, and only almost linearly with the
length of a chain, its advantage over a converged Davidson solver grows with the number of levels. For a molecular
model, a quantum device, and an atomic chain, it reached factors of \RpChAllRatioThirtyTwo\ to
\RvMorWtwoRatioThirtyTwo\ for the largest windows on 32 cores, with
errors of $10^{-4}$\,a.u.\ or less. The ground state comes with bounds that need no full-grid solve, the densities
have an error controlled by $K$, and the semiclassical variant yields a three-dimensional wave function that, unlike
WKB, remains finite at the turning points.

The conditional-mode expansion applies wherever many levels of one potential, or a
three-dimensional density, are needed. In density functional theory, a Kohn--Sham cycle~\cite{KohnSham65} poses
exactly this many-orbital, single-particle problem. Orbital-free approaches instead need the noninteracting kinetic
energy without orbitals, from approximations built on linear response~\cite{WangTeter92} or learned from
data~\cite{Snyder12,Brockherde17}, or, in the potential-functional
route~\cite{Cangi11PFT,Cangi13}, from the density as a functional of the potential, $n[v]$. Semiclassical
approximations to $n[v]$ exist so far only in one dimension~\cite{Elliott08,Cangi10,Ribeiro15,RibeiroBurke17}, whereas \CME{K} computes $n[v]$ in three dimensions. \CME{SC} moreover produces a three-dimensional
semiclassical density that remains finite at the turning surfaces bounding the classically forbidden regions of
molecules and crystals~\cite{Kaplan21}. The same many-level structure recurs in cigar-shaped
traps~\cite{Gorlitz01,Olshanii98,Haller10} and optical lattices~\cite{Bloch08}, in nanotubes~\cite{Hamada92,Kuemmeth08},
along chemical reaction paths~\cite{Miller80,Richardson16}, and in gate-voltage sweeps of coupled-dot
nanowires~\cite{Dvir23,Bordin23}, where every point is a many-level problem of the kind solved here.

\paragraph*{Acknowledgments.}
This work was supported by the Center for Advanced Systems Understanding (CASUS), which is financed by Germany’s Federal Ministry of Research, Technology and Space (BMFTR) and by the Saxon State government out of the State budget approved by the Saxon State Parliament. Computations were performed on the ROSI cluster at Helmholtz--Zentrum Dresden--Rossendorf. The author used the AI assistant Claude (Anthropic) for language editing and for implementing the
numerical calculations. The author reviewed and verified all text and results and takes full responsibility for them.

\paragraph*{Data availability.}
The data that support the findings of this article are openly available~\cite{CMEdata}.

\bibliography{references}

\end{document}


\title{Supplemental Material for\\ ``Conditional-mode expansion: Many three-dimensional eigenstates from
two-dimensional cross sections''}

\author{Attila Cangi}
\email{a.cangi@hzdr.de}
\affiliation{Center for Advanced Systems Understanding (CASUS), 02826 G\"orlitz, Germany}
\affiliation{Helmholtz-Zentrum Dresden-Rossendorf (HZDR), 01328 Dresden, Germany}

\date{\today}

\maketitle

\section{Error bounds}\label{S-sec:bounds}

\subsection{Origin of the bounds}
Both bounds on the ground-state energy in Eq.~(11) of the Letter have a physical origin. The \CME{1} state
$\Psi_{\rm CME}$ is a three-dimensional trial state, so its energy $E_{\rm CME}$ lies above the exact one. For the
lower bound, note that deforming the cross section costs kinetic energy, $\tfrac12G\ge0$, and that no cross section
has a lower slice energy than the slice ground state $\varepsilon_0(z)$. A particle that is given this energy at
every $z$, but is charged nothing for deforming, therefore lies below the exact energy, at
\begin{equation}
\Ead=\min\operatorname{spec}\Big[-\frac{1}{2M}\partial_z^2+\varepsilon_0(z)\Big].
\label{S-eq:ead}
\end{equation}
Since $\Ead$ requires only one longitudinal solve, the difference $E_{\rm CME}-\Ead$ measures the error without a
full-grid solve. An accurate energy does not imply an accurate state, however, because weight on a nearby level costs
little energy. The state bound in Eq.~(11) of the Letter therefore divides the energy excess by the gap to the next
level of the ground state's symmetry. For excited levels, only the upper bounds remain: \CME{K} levels decrease with $K$, and
the counts and errors of the stopping rule are checked against the reference.

\subsection{Known results}
The upper bound $E_0\le E_{\rm CME}$ is the variational principle, since $\Psi_{\rm CME}$ is a normalized trial
state on the same grid. The lower bound $\Ead\le E_0$ is the adiabatic bound of Brattsev~\cite{Brattsev65} and
Epstein~\cite{Epstein66}. It rests on two facts only, namely $H_\perp(z)\ge\varepsilon_0(z)$ at every $z$ and
$|\partial_z\|\Psi_z\||\le\|\partial_z\Psi_z\|$ for the slice $\Psi_z=\Psi(\cdot,z)$ of any state, so that no gap,
no adiabaticity, and no reference calculation enter. The state bound is the Eckart--Weinberger
inequality~\cite{Eckart30,Weinberger60}. If $L_2>E_{\rm CME}$ bounds the next level of the ground state's symmetry
from below, the weight of $\Psi_{\rm CME}$ outside the ground state is at most $(E_{\rm CME}-E_0)/(L_2-E_0)$, and
replacing $E_0$ by $\Ead$ in numerator and denominator only weakens this bound.

\subsection{A lower bound to the next level}
The adiabatic bound holds for the ground state only. For an excited state, the adiabatic value is an upper
bound~\cite{Epstein68}, so $L_2$ needs a construction of its own. We build a comparison operator in the sense of the
method of intermediate problems~\cite{Weinstein34,Bazley60,BazleyFox61} from the transverse data that the \CME{1}
solve already computes, namely $\varepsilon_0$, $\varepsilon_1$, and $G$.

\emph{Statement.} Let $T=-\frac{1}{2M}\partial_z^2$ on the $z$ interval, and let the slice decomposition respect the
symmetry sector $\Sigma$ of the ground state, i.e., the symmetry maps $\vphi_{0,z}$ to $\vphi_{0,-z}$. For weights
$\eta,\eta'\in(0,1)$ define the two operators on $z$ alone,
\begin{equation}
\begin{aligned}
A_0&=(1-\eta)T+\varepsilon_0-\tfrac12\big(1/\eta'-1\big)G,\\
A_1&=(1-\eta')T+\varepsilon_1-\frac{G}{2\eta},
\end{aligned}
\label{S-eq:A}
\end{equation}
let $\lambda_2^\Sigma(A_0)$ be the second eigenvalue of $A_0$ on the $z$-parity subspace of $\Sigma$, and let
$\lambda_1(A_1)$ be the lowest eigenvalue of $A_1$. Then the second eigenvalue $E_1^\Sigma$ of $H$ in $\Sigma$
satisfies
\begin{equation}
E_1^\Sigma\ge L_2=\sup_{\eta,\eta'\in(0,1)}\min\big\{\lambda_2^\Sigma(A_0),\,\lambda_1(A_1)\big\}.
\label{S-eq:L2}
\end{equation}

\emph{Derivation.} Decompose every slice as $\Psi_z=a(z)\,\vphi_{0,z}+\xi(z)$ with
$\langle\vphi_{0,z}|\xi(z)\rangle=0$. Because $\vphi_{0,z}$ is an eigenmode of $H_\perp(z)$, the transverse energy
obeys $\langle\Psi_z|H_\perp|\Psi_z\rangle\ge\varepsilon_0|a|^2+\varepsilon_1\|\xi\|^2$ exactly. For the kinetic
energy, $\langle\vphi_{0,z}|\partial_z\xi\rangle=-\langle\partial_z\vphi_{0,z}|\xi\rangle$ gives
\begin{equation}
\begin{aligned}
\|\partial_z\Psi_z\|^2={}&|a'|^2+MG|a|^2+\|\partial_z\xi\|^2\\
&-2\operatorname{Re}\big(a'^*\langle\partial_z\vphi_{0,z}|\xi\rangle\big)\\
&+2\operatorname{Re}\big(a^*\langle\partial_z\vphi_{0,z}|\partial_z\xi\rangle\big).
\end{aligned}
\label{S-eq:kin}
\end{equation}
With $\|\partial_z\vphi_{0,z}\|^2=MG$, the Cauchy--Schwarz inequality, and $2|XY|\le w|X|^2+|Y|^2/w$, applied with
$w=\eta$ to the first cross term and $w=\eta'$ to the second, this yields
\begin{equation}
\begin{aligned}
\frac{1}{2M}\|\partial_z\Psi_z\|^2\ge{}&\frac{1-\eta}{2M}|a'|^2-\tfrac12\big(1/\eta'-1\big)G|a|^2\\
&+\frac{1-\eta'}{2M}\|\partial_z\xi\|^2-\frac{G}{2\eta}\|\xi\|^2 .
\end{aligned}
\label{S-eq:kinbound}
\end{equation}
Together with the transverse energy, $\langle\Psi|H|\Psi\rangle\ge\langle a|A_0|a\rangle+\langle\xi|A_1|\xi\rangle$
for every $\Psi$. Now let $S$ be a two-dimensional subspace of $\Sigma$ and $\pi:\Psi\mapsto a$ the projection onto
the lowest slice mode. If $\pi(S)$ is less than two-dimensional, $S$ contains a normalized state with $a\equiv0$,
whose energy is at least $\lambda_1(A_1)$. Otherwise, by the min--max principle, $\pi(S)$ contains an $a$ with
$\langle a|A_0|a\rangle\ge\lambda_2^\Sigma(A_0)\|a\|^2$, and the state in $S$ that projects onto it has an energy of
at least $\lambda_2^\Sigma(A_0)\|a\|^2+\lambda_1(A_1)\|\xi\|^2\ge\min\{\lambda_2^\Sigma(A_0),\lambda_1(A_1)\}$.
Every two-dimensional subspace of $\Sigma$ thus contains a state with at least this energy, and the min--max
characterization of $E_1^\Sigma$ gives Eq.~\eqref{S-eq:L2}. No information about the exact ground state enters.
The weights are not fit parameters: every pair gives a valid bound, and the supremum is taken because the split of
the two cross terms is arbitrary. Each pair costs two $N_z\times N_z$ eigensolves.

\subsection{Assumptions}
Three assumptions underlie the bounds. (i)~\emph{Lower bounds as inputs.} Both $\Ead$ and $L_2$ require lower
bounds on $\varepsilon_0$ and $\varepsilon_1$ at every slice, whereas computed slice energies are Ritz values, i.e.,
upper bounds. They must therefore be lowered by a margin or replaced by verified lower enclosures. An upper bound on
$G$ suffices, because $G$ enters both $A_0$ and $A_1$ with a negative sign. (ii)~\emph{Grid.} Given such lower
bounds, the bracket $\Ead\le E_0\le E_{\rm CME}$ holds exactly for the assembled matrix on the grid. The bound on
$L_2$ is derived for continuous $z$. On the sine grid, whose kinetic matrix is dense, it is validated against the
same-grid second eigenvalue rather than proved. (iii)~\emph{Symmetry.} The derivation requires the slice
decomposition to respect the symmetry sector of the ground state. Sharper bounds restricted to a single parity
are checked numerically, not proved.

\section{Model systems}\label{S-sec:models}
\begin{figure*}[t]
\includegraphics[width=\textwidth]{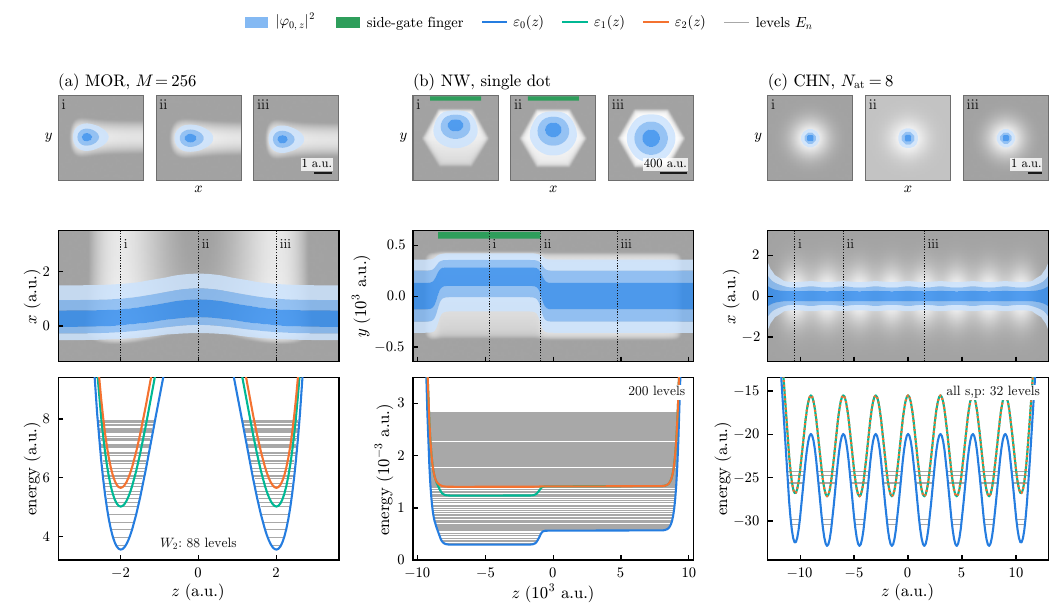}
\caption{The three model systems, each shown by three cross sections, a section through its axis and its slice
spectrum. Top: the potential on the cross sections i--iii (gray, white where low, measured from the minimum on the
slice) and the lowest conditional mode $|\vphi_{0,z}|^2$ (blue, contours at 10, 40, and 80\% of its maximum). Middle: the potential on
the plane through the axis ($y=0$ in MOR and CHN, $x=0$ in NW, which contains the side-gate field), with
$|\vphi_{0,z}|^2$ normalized on every slice. Dotted lines mark the cross sections. Bottom: slice energies
$\varepsilon_0$, $\varepsilon_1$, $\varepsilon_2$ and the reference levels of the largest window, each level drawn where
$\varepsilon_0(z)<E_n$. (a)~MOR, stretching Morse system with heavy longitudinal mass ($M=256$): the Morse bond along $x$
stretches over the barrier between the two longitudinal wells, shown for the \MLnLevels-level window $W_2$. (b)~NW, gate-defined InAs nanowire, single
dot: the side-gate finger (green) pulls the mode toward the gate and lowers the subband edge by \RvNwShiftAu\,a.u., shown for the
\RvNwWinTwohundred-level window. (c)~CHN, chain of Gaussian model atoms ($N_{\rm at}=8$): every slice crosses one atom, and
$\varepsilon_1=\varepsilon_2$ (dotted), shown for the window of all s and p levels.}
\label{fig:sys}
\end{figure*}

The Letter tests the method on three model systems, shown in Fig.~\ref{fig:sys}, each representing a field in which
many levels of one three-dimensional potential are needed: molecular vibrations (MOR), quantum devices (NW), and
electronic structure (CHN). All quantities are given in atomic units ($\hbar=m_e=e=1$). For NW, the common units of
device physics are added. Each system has the Hamiltonian
\begin{equation}
H=-\frac{1}{2m_\perp}\big(\partial_x^2+\partial_y^2\big)-\frac{1}{2M}\,\partial_z^2+V(x,y,z)
\label{S-eq:H}
\end{equation}
on a box with Dirichlet walls, with the masses given below.

MOR is a stretching Morse system, i.e., a particle with transverse mass $m_\perp=1$ and longitudinal mass $M=256$
whose transverse Morse bond stretches along $z$. Here, the heavy mass separates the longitudinal and transverse scales.
Its potential is
\begin{align}
V={}&D\big[1-e^{-\alpha(z)[x-x_0(z)]}\big]^2+8y^2+0.6\,(z^2-4)^2\nonumber\\
&+0.45\,yz+0.3\,z\,e^{-z^2/2}\,xy,
\label{S-eq:Vmor}
\end{align}
with $\alpha(z)=a_0\big(1-0.3\,e^{-z^2/2}\big)$, $x_0(z)=s\,e^{-z^2/2}$, $D=3$, $a_0=1.6$, and $s=0.4$. It has the
structure of a reaction-path Hamiltonian~\cite{Miller80}. The heavy coordinate $z$ moves in the symmetric double well
$0.6\,(z^2-4)^2$, like a reaction coordinate, and at the barrier the Morse bond along $x$ lengthens by $s$ and softens
as $\alpha$ decreases by 30\%. Through $\alpha$, $x_0$, and the last two terms, the cross section changes with $z$, so
that $V$ is not separable. The model is generic, in units $\hbar=m=1$, and is not fitted to a particular molecule.

NW is a gate-defined nanowire, the platform of Majorana and spin--orbit qubit
proposals~\cite{Woods20,NadjPerge10,NadjPerge12,Dvir23}, whose subbands are resolved by conductance
quantization~\cite{Kammhuber16}. It is described in the single-band effective-mass approximation, with
$m_\perp=M=m^*=\RvNwMstar$ (InAs), and without spin--orbit coupling, Zeeman splitting, or self-consistent
electrostatics. A surface barrier holds the electron in a hexagonal wire, end barriers hold it in a gated segment, and
a side-gate finger over part of the segment adds a transverse field,
\begin{align}
V={}&V_{\rm w}\,\sigma\!\Big(\frac{h(x,y)}{w_{\rm w}}\Big)+V_{\rm e}\,\sigma\!\Big(\frac{|z|-L_z/2}{w_{\rm e}}\Big)
-F(z)\,y,\nonumber\\
F(z)={}&F_0\Big[\sigma\Big(\frac{z-z_1}{w_{\rm f}}\Big)-\sigma\Big(\frac{z-z_2}{w_{\rm f}}\Big)\Big],
\label{S-eq:Vnw}
\end{align}
with $\sigma(t)=\tfrac12(1+\tanh t)$. Here
$h(x,y)=\max_k\big(x\cos\theta_k+y\sin\theta_k\big)-R\cos\frac{\pi}{6}$, with $\theta_k=\frac{\pi}{2}+\frac{k\pi}{3}$
and $k=0,\dots,5$, is positive outside a regular hexagon of circumradius $R$, which has flat facets normal to $y$ and
vertices on the $x$ axis, and $F(z)$ is the field under a finger from $z_1$ to $z_2$. In device units, the surface
barrier has $R=\RvNwR$\,nm, $V_{\rm w}=0.99$\,eV, and $w_{\rm w}=3$\,nm, the gated segment has $L_z=\RvNwLz\,\mu$m,
$V_{\rm e}=\RvNwVend$\,meV, and $w_{\rm e}=20$\,nm, and the finger has $F_0=\RvNwFzero$\,MV/m, $z_1=-450$\,nm,
$z_2=-50$\,nm, and $w_{\rm f}=15$\,nm. These values convert to atomic units with 1\,nm${}=18.9$\,a.u.\ and
1\,meV${}=3.67\times10^{-5}$\,a.u. The field tilts the cross section under the finger and shifts the subband edge by
\RvNwShiftAu\,a.u.\ (\RvNwShift\,meV). Hence, $V$ is not separable: the best additive model leaves a relative residual of \RvNwAnova, and the
ground slice mode turns by \RvNwRotDeg$^\circ$ across the finger edge. The transverse spacing
$\Delta_\perp=\min_z[\varepsilon_1(z)-\varepsilon_0(z)]={}$\RvNwDperpAu\,a.u.\ (\RvNwDperpMeV\,meV) far exceeds the
longitudinal one, so that \RvNwModesNinety\ slice modes carry a window of \RvNwWinNinety\ levels, and
\RvNwModesTwohundred\ modes one of \RvNwWinTwohundred\ levels. We use windows of \RvNwWinThirty, \RvNwWinNinety, and
\RvNwWinTwohundred\ levels on \RvNwNpts\ grid points.

CHN is a chain of $N_{\rm at}=\RvChNats$ Gaussian model atoms along $z$, with $m_\perp=M=1$ and
\begin{equation}
V=-V_0\sum_{a=0}^{N_{\rm at}-1}\exp\!\Big(-\frac{x^2+y^2+(z-z_a)^2}{2\sigma^2}\Big),
\label{S-eq:Vchn}
\end{equation}
where $z_a=\big(a-\frac{N_{\rm at}-1}{2}\big)d$, $V_0=38$, $\sigma=1$, and $d=\RvChD$. Its $2N_{\rm at}$ electrons are
noninteracting and fill the lowest $N_{\rm at}$ levels. Each isolated atom binds one 1s and three 2p states. In the
chain, each of these becomes a group of $N_{\rm at}$ levels. The atomic 1s--2p gap, \RvAtomSP\,a.u., far exceeds the
spread of each group, so that the s levels lie well below the p levels. We call the lowest $4N_{\rm at}$ levels the s
and p levels, and the $2N_{\rm at}$ of them without a transverse node the s and $p_z$ levels. The two end atoms bind states that split off from the s levels, which is a
finite-chain effect.

\section{Accuracy and timing of all methods for all model systems}\label{S-sec:tables}
Tables~\ref{tab:accuracy} and \ref{tab:timing} collect the accuracy and the timing of every method for every model
system. The Letter discusses selected values from these tables.

\subsection{Accuracy}
We measure three errors against DAV on the same grid. The eigenvalue error is $\max_n|\Delta E_n|$ over the levels of
a window, where $\Delta E_n=E_n-E_n^{\rm ref}$ compares each level $E_n$ returned by a method with the nearest
reference level $E_n^{\rm ref}$. The infidelity
$1-|\langle\Psi|\Psi_0\rangle|^2$ compares the ground state $\Psi$ with the DAV ground state $\Psi_0$. The density
error is $\tfrac{1}{N_e}\int|n-n_{\rm ref}|\,\dd^3r$, where $n(\mathbf r)=2\sum_{j<N_e/2}|\psi_j(\mathbf r)|^2$ is the density of $N_e$ spin-degenerate noninteracting electrons in the lowest $N_e/2$ levels of the method. Table~\ref{tab:accuracy} lists all
three for every method and model system.

Figure~\ref{fig:levels} resolves the eigenvalue error level by level for the largest window of each system, in
absolute terms and relative to $|E_n^{\rm ref}|$, with the energy zero of $V$ in Sec.~\ref{S-sec:models}. \CME{K} at
its stopping $K$ returns every level, and its error rises toward the top of each window. \CME{1} misses every level
with a transverse node, namely 54 of 88 levels in MOR, 83 of 200 in NW, and the 64 $p_x$ and $p_y$ levels in CHN, and
for most levels that it finds, its error lies two to four orders of magnitude above that of \CME{K}.

In CHN, \CME{1} yields the s and $p_z$ levels to within \RvChOneSp\,a.u., with a ground-state infidelity of
\RvChOneInf\ and a density error of \RvChOneDens. \CME{K} with $K=4$ lowers these to \RvChKfourSp\,a.u.,
\RvChKfourInf, and \RvChKfourDens, and $K=10$ yields all \RvChAllNlevMax\ s and p levels of the longest chain to
within \RvChKtenAll\,a.u. These errors are the same for $N_{\rm at}=\RvChNats$ to the digits quoted, because $K$ is
set by the atom, not by the chain length. In NW, \CME{K} yields the \RvNwWinThirty-, \RvNwWinNinety-, and
\RvNwWinTwohundred-level windows with $K=\RvNwKtightThirty$, \RvNwKtightNinety, and \RvNwKtightTwohundred\ to within
\RvNwErrThirtyPerp, \RvNwErrNinetyPerp, and \RvNwErrTwohundredPerp\ of $\Delta_\perp$, the ground state to an
infidelity of \RvNwInfThirty, and the density to between \RvNwDensTwohundred\ and \RvNwDensThirty. \CME{1} alone
finds only \RvNwOneFoundNinety\ and \RvNwOneFoundTwohundred\ of the levels of the larger windows, missing those with
a transverse node. In MOR, \CME{K} with $K=\RsBandMorK$ finds all \RsBandMorN\ levels of the
larger window to within \RsBandMorKerr\,a.u.

\subsection{Three-dimensional semiclassical wave function of MOR}
\CME{SC} uses the uniform marginal $\chi_W\propto(\zeta')^{-1/2}D_0(\sqrt2\,\zeta)$ of Eq.~(10) of the Letter. The map
$\zeta(z)$ equates actions, $\int_{z_-}^{z}|p|\,\dd z'=\int_{-1}^{\zeta}\sqrt{|1-s^2|}\,\dd s$ with $p=\sqrt{2M(E-u)}$,
so that the turning points $z_\pm$ of the well, defined by $u(z_\pm)=E$, map to $\zeta=\pm1$. The energy $E$ is fixed
by $\int_{z_-}^{z_+}p\,\dd z=\pi/2$. For a single well, $\chi_W$ is the well state itself.

\begin{figure*}[t]
\includegraphics[width=\textwidth]{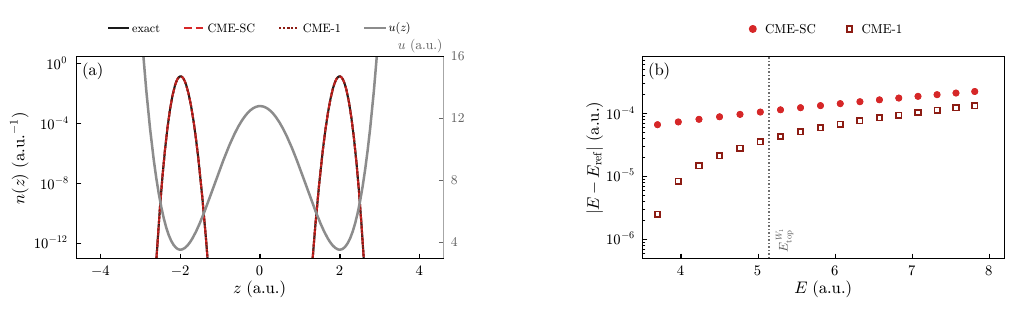}
\caption{\CME{SC} versus the exact state in MOR. (a)~Ground-state density along $z$,
$n(z)=2\int|\Psi|^2\,\dd x\,\dd y$, of the exact state, \CME{SC} and \CME{1}, with the marginal potential $u(z)$
(gray, right axis). (b)~Level errors of \CME{SC} and \CME{1} in the \MLnLevels-level window $W_2$, both $z$-parity sectors, for the levels without
a transverse node. The dotted line marks the top of the \RsBandMorWoneN-level window $W_1$.}
\label{fig:scS}
\end{figure*}

\begin{figure*}[t]
\includegraphics[width=\textwidth]{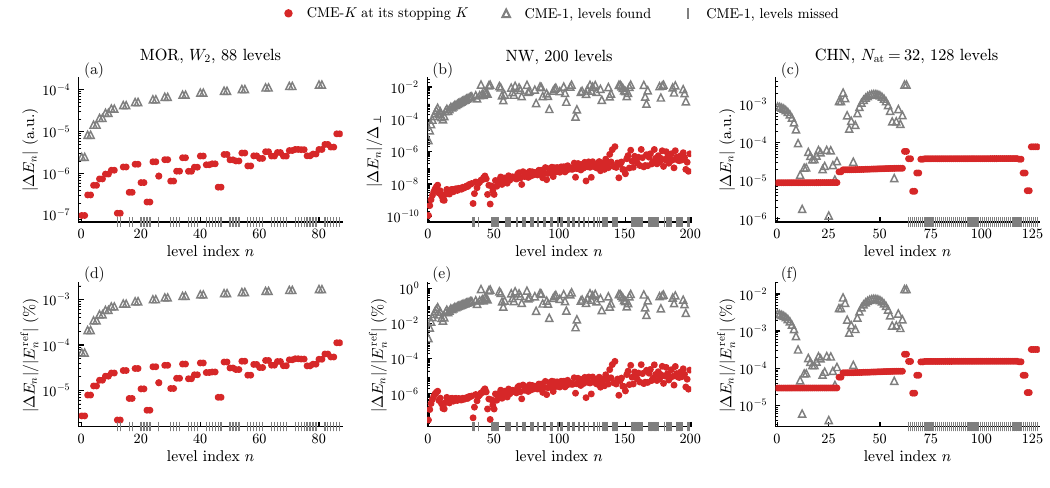}
\caption{Error of every level of the largest window of each model system against DAV on the same grid, versus the
level index $n$, with $n=0$ for the ground state. (a)--(c)~Absolute error $|\Delta E_n|=|E_n-E_n^{\rm ref}|$, in a.u.\ for
MOR and CHN and in units of $\Delta_\perp$ for NW. (d)--(f)~Relative error $|\Delta E_n|/|E_n^{\rm ref}|$ in percent,
with the energy zero of $V$ in Sec.~\ref{S-sec:models}. Filled circles show \CME{K} at its stopping $K$ ($K=6$ for MOR,
$K=10$ for NW and CHN), open triangles \CME{1} for the levels that it returns, and ticks on the lower axis the levels
that \CME{1} misses. Each level is compared with the nearest reference level, in MOR within its $z$-parity sector.
(a,d)~MOR, window $W_2$ (88 levels). (b,e)~NW (200 levels). (c,f)~CHN with $N_{\rm at}=32$ (all 128 s and p levels).}
\label{fig:levels}
\end{figure*}

Figure~\ref{fig:scS} complements Fig.~4 of the Letter. It shows the ground-state density of MOR along $z$ and the
level errors of \CME{SC} and \CME{1}. In MOR, whose marginal has two wells separated by a barrier, where the bond is stretched, \CME{SC} places the ground level \RvMorScdE\,a.u.\ above the exact one, and its state has an
infidelity of \RvMorScInf\ and a density error of \RvMorScDens. The density along $z$ follows the exact one through
both wells and the barrier [Fig.~\ref{fig:scS}(a)]. Applied level by level, the same construction yields all levels
of the \RsBandMorWoneN-level window $W_1$ to within \RvMorScWoneErr\,a.u.\ and, like \CME{1}, the
\RvMorScWtwoFound\ levels of the \MLnLevels-level window $W_2$ without a transverse node to within
\RvMorScWtwoErr\,a.u.\ [Fig.~\ref{fig:scS}(b)].

\begin{table*}[!t]
\caption{%
Accuracy of the three approximations for every model system and window, measured against DAV on the same grid.
The eigenvalue error is $\max_n|\Delta E_n|$ over the window, where $\Delta E_n=E_n-E_n^{\rm ref}$ compares each level
$E_n$ returned by a method with the nearest reference level $E_n^{\rm ref}$. It is given in a.u.\ for MOR and CHN and
in units of $\Delta_\perp$ for NW, and in the ground-state rows it is the error of the ground level alone. $N_{\rm lev}$
is the number of levels in the window and $K$ the number of slice modes of CME-$K$ in that row. A bracket
[found/total] gives the number of window levels that a method returns when it is fewer than $N_{\rm lev}$. The
infidelity is that of the single-particle ground state, and the density error is that of the ground state of $N_e$
spin-degenerate noninteracting electrons in the lowest $N_e/2$ levels of each method, with $N_e/2=N_{\rm lev}$ in the
window rows of MOR and NW, $N_e=2N_{\rm at}$ for CHN, and $N_e=2$ in the ground-state rows. Both are taken at the $K$
of the row. CME-SC has no $K$, so its infidelity is the same in every row of a system. ``—'' marks a cell that does not
apply, with the reason in the notes.}
\label{tab:accuracy}
\footnotesize
\let\TabTimes\times\def\times{\mathord{\TabTimes}}%
\setlength{\tabcolsep}{1.0pt}
\renewcommand{\arraystretch}{1.05}
\begin{ruledtabular}
\begin{tabular}{@{}l r r c c c c c c c c c@{}}
\multicolumn{3}{@{}l}{} & \multicolumn{3}{c}{eigenvalue error} & \multicolumn{3}{c}{ground-state infidelity}
& \multicolumn{3}{c}{density error}\\
\multicolumn{3}{@{}l}{} & \multicolumn{3}{c}{$\max_n|E_n-E_n^{\rm ref}|$} & \multicolumn{3}{c}{$1-|\langle\Psi|\Psi_0\rangle|^2$}
& \multicolumn{3}{c}{$\frac{1}{N_e}\int|n-n_{\rm ref}|\,d^3r$}\\
\cline{4-6}\cline{7-9}\cline{10-12}
window & $N_{\rm lev}$ & $K$ & CME-1 & CME-$K$ & CME-SC & CME-1 & CME-$K$ & CME-SC
& CME-1 & CME-$K$ & CME-SC\\
\hline
\multicolumn{12}{@{}l}{\textit{MOR}: stretching Morse system, $M=256$, eigenvalue errors in a.u.}\\
$W_1$ & 12 & $2$ & $3.6{\times}10^{-5}$ & $2.1{\times}10^{-5}$ & \RvMorScWoneErr & \RvMorWoneOneInf & \RvMorWoneKInf & \RvMorScInf & \RvMorWoneOneDens & \RvMorWoneKDens & \RvMorScWoneDens\\
$W_2$ & 88 & $6$ & $1.3{\times}10^{-4}$ [34/88] & $8.9{\times}10^{-6}$ & \RvMorScWtwoErr\ [\RvMorScWtwoFound/88] & \RvMorWtwoOneInf & \RvMorWtwoKInf & \RvMorScInf & \RvMorWtwoOneDens\ [34/88] & \RvMorWtwoKDens & \RvMorScWtwoDens\ [\RvMorScWtwoFound/88]\\
ground state & 1 & $6$ & $2.5{\times}10^{-6}$ & $1.0{\times}10^{-7}$ & \RvMorScdE & \RvMorGsOneInf & \RvMorGsKInf & \RvMorScInf & \RvMorGsOneDens & \RvMorGsKDens & \RvMorScDens\\
\hline
\multicolumn{12}{@{}l}{\textit{NW}: gate-defined InAs nanowire, eigenvalue errors in units of $\Delta_\perp={}$\RvNwDperpAu\,a.u.\ (\RvNwDperpMeV\,meV)}\\
window & \RvNwWinThirty & $\RvNwKtightThirty$ & \RvNwOneErrThirtyPerp & \RvNwErrThirtyPerp & —\,$^{\rm a}$ & \RvNwOneInfThirty & \RvNwInfThirty & \RvNwGsScInf & \RvNwOneDensThirty & \RvNwDensThirty & —\,$^{\rm a}$\\
window & \RvNwWinNinety & $\RvNwKtightNinety$ & \RvNwOneErrNinetyPerp\ [\RvNwOneFoundNinety] & \RvNwErrNinetyPerp & —\,$^{\rm a}$ & \RvNwOneInfNinety & \RvNwInfNinety & \RvNwGsScInf & \RvNwOneDensNinety\ [\RvNwOneFoundNinety] & \RvNwDensNinety & —\,$^{\rm a}$\\
window & \RvNwWinTwohundred & $\RvNwKtightTwohundred$ & \RvNwOneErrTwohundredPerp\ [\RvNwOneFoundTwohundred] & \RvNwErrTwohundredPerp & —\,$^{\rm a}$ & \RvNwOneInfTwohundred & \RvNwInfTwohundred & \RvNwGsScInf & \RvNwOneDensTwohundred\ [\RvNwOneFoundTwohundred] & \RvNwDensTwohundred & —\,$^{\rm a}$\\
ground state & 1 & $\RvNwGsK$ & \RvNwGsOnePerp & \RvNwGsKPerp & \RvNwGsScPerp & \RvNwGsOneInf & \RvNwGsKInf & \RvNwGsScInf & \RvNwGsOneDens & \RvNwGsKDens & \RvNwGsScDens\\
\hline
\multicolumn{12}{@{}l}{\textit{CHN}: chain of Gaussian model atoms, spacing 3.0 a.u., rows labeled by $N_{\rm at}$ and window, eigenvalue errors in a.u.}\\
8, s+p$_z$ & 16 & $4$ & $3.4{\times}10^{-3}$ & $5.9{\times}10^{-5}$ & —\,$^{\rm d}$ & $4.7{\times}10^{-5}$ & $3.4{\times}10^{-7}$ & —\,$^{\rm d}$ & $7.6{\times}10^{-3}$ & $4.2{\times}10^{-4}$ & —\,$^{\rm d}$\\
8, all s,p & 32 & $10$ & $3.4{\times}10^{-3}$ [16/32] & $7.8{\times}10^{-5}$ & —\,$^{\rm d}$ & $4.7{\times}10^{-5}$ & $3.4{\times}10^{-7}$ & —\,$^{\rm d}$ & $7.6{\times}10^{-3}$ & $4.2{\times}10^{-4}$ & —\,$^{\rm d}$\\
16, s+p$_z$ & 32 & $4$ & $3.4{\times}10^{-3}$ & $5.9{\times}10^{-5}$ & —\,$^{\rm d}$ & $4.7{\times}10^{-5}$ & $3.4{\times}10^{-7}$ & —\,$^{\rm d}$ & $7.5{\times}10^{-3}$ & $4.1{\times}10^{-4}$ & —\,$^{\rm d}$\\
16, all s,p & 64 & $10$ & $3.4{\times}10^{-3}$ [32/64] & $7.8{\times}10^{-5}$ & —\,$^{\rm d}$ & $4.7{\times}10^{-5}$ & $3.4{\times}10^{-7}$ & —\,$^{\rm d}$ & $7.5{\times}10^{-3}$ & $4.1{\times}10^{-4}$ & —\,$^{\rm d}$\\
32, s+p$_z$ & 64 & $4$ & $3.4{\times}10^{-3}$ & $5.9{\times}10^{-5}$ & —\,$^{\rm d}$ & $4.7{\times}10^{-5}$ & $3.4{\times}10^{-7}$ & —\,$^{\rm d}$ & $7.5{\times}10^{-3}$ & $4.1{\times}10^{-4}$ & —\,$^{\rm d}$\\
32, all s,p & 128 & $10$ & $3.4{\times}10^{-3}$ [64/128] & $7.8{\times}10^{-5}$ & —\,$^{\rm d}$ & $4.7{\times}10^{-5}$ & $3.4{\times}10^{-7}$ & —\,$^{\rm d}$ & $7.5{\times}10^{-3}$ & $4.1{\times}10^{-4}$ & —\,$^{\rm d}$\\
\hline
\end{tabular}
\end{ruledtabular}
\vspace{2pt}
{\scriptsize
\setlength{\parindent}{0pt}
\textit{a}: In NW, CME-SC was computed for the ground state only. It is listed in the ground-state row, so a window column has nothing to report.\par
\textit{d}: CME-SC is not computed for CHN: the marginal is multi-well there and the construction is not used.\par
}
\end{table*}

\begin{table*}[!t]
\caption{%
Cost of the three approximations for every model system and window, in seconds ($N_{\rm lev}$ levels,
$P$ cores).  Each entry is the minimum over the repeats of its cell.  CME-1 is timed as the $K=1$
step of the CME-$K$ ladder. The time of CME-$K$ includes all smaller $K$ that it computes before its stopping rule
ends, including the look-ahead step of that rule, and the $K$ at which it stops is given in the $K$ column. The largest
speed-up of each system is printed in bold.  ``DAV conv.'' is preconditioned Davidson at residual $\le10^{-8}$, and ``> cap, not
converged'' reports a cell whose wall cap was reached first. ``DAV match'' is Davidson stopped at an
error target matched to CME-$K$ ($10^{-3}$\,a.u.\ for MOR and CHN, and $10^{-3}\Delta_\perp$ for NW), and its entry is the
wall time of the run at the loosest residual tolerance that meets the target.  The last column is the speed-up
$\eta$, the time of DAV conv.\ divided by that of CME-$K$,
formed only within one campaign on one machine: the MOR rows and the one-core CHN rows were measured in one campaign,
and the NW rows and the 32-core CHN rows in a second. The DAV match entries of MOR and of the one-core CHN rows for
all s,p levels, the CME-1 entries of NW and all CME-SC entries were measured in a third, all on dedicated nodes of the same cluster, and no
ratio is formed between campaigns.  ``—'' marks
a cell that does not apply, with the reason in the notes.}
\label{tab:timing}
\footnotesize
\setlength{\tabcolsep}{2.5pt}
\renewcommand{\arraystretch}{1.05}
\begin{ruledtabular}
\begin{tabular}{@{}l r r r c c c c c c@{}}
window & $N_{\rm lev}$ & $P$ & $K$ & CME-1 & CME-$K$ & CME-SC & DAV conv. & DAV match
& $\eta$\\
\hline
\multicolumn{10}{@{}l}{\textit{MOR}: stretching Morse system, $M=256$}\\
$W_1$ & 12 & 1 & $2$ & $4.3$ & $8.5$ & $\RvMorScT$\,$^{\rm f}$ & $46.6$ & $\RvMorWoneMatchOne$ & $5.5$\\
$W_1$ & 12 & 32 & $2$ & $0.6$ & $1.1$ & $\RvMorScT$\,$^{\rm f}$ & $28.2$ & $\RvMorWoneMatchThirtyTwo$ & $26$\\
$W_2$ & 88 & 1 & $6$ & $4.3$ & $26.7$ & $\RvMorScT$\,$^{\rm f}$ & $1645$ & $\RvMorWtwoMatchOne$ & $62$\\
$W_2$ & 88 & 32 & $6$ & $0.6$ & $3.7$ & $\RvMorScT$\,$^{\rm f}$ & $1284$ & $\RvMorWtwoMatchThirtyTwo$ & $\mathbf{351}$\\
\hline
\multicolumn{10}{@{}l}{\textit{NW}: gate-defined InAs nanowire}\\
window & \RvNwWinThirty & 1 & $\RvNwKtightThirty$ & \RvNwOneTThirty & \RvNwFkThirty & \RvNwGsScT\,$^{\rm l}$ & \RvNwDavThirty & \RvNwMatchThirty & \RvNwRatioThirty\\
window & \RvNwWinThirty & 32 & $\RvNwKtightThirty$ & —\,$^{\rm p}$ & \RpNwFkThirty & —\,$^{\rm p}$ & \RpNwDavThirty & \RpNwMatchThirty & \RpNwRatioThirty\\
window & \RvNwWinNinety & 1 & $\RvNwKtightNinety$ & \RvNwOneTNinety & \RvNwFkNinety & \RvNwGsScT\,$^{\rm l}$ & \RvNwDavNinety & \RvNwMatchNinety & \RvNwRatioNinety\\
window & \RvNwWinNinety & 32 & $\RvNwKtightNinety$ & —\,$^{\rm p}$ & \RpNwFkNinety & —\,$^{\rm p}$ & \RpNwDavNinety & \RpNwMatchNinety & \RpNwRatioNinety\\
window & \RvNwWinTwohundred & 1 & $\RvNwKtightTwohundred$ & \RvNwOneTTwohundred & \RvNwFkTwohundred & \RvNwGsScT\,$^{\rm l}$ & \RvNwDavTwohundred & \RvNwMatchTwohundred & \RvNwRatioTwohundred\\
window & \RvNwWinTwohundred & 32 & $\RvNwKtightTwohundred$ & —\,$^{\rm p}$ & \RpNwFkTwohundred & —\,$^{\rm p}$ & \RpNwDavTwohundred & \RpNwMatchTwohundred & \textbf{\RpNwRatioTwohundred}\\
\hline
\multicolumn{10}{@{}l}{\textit{CHN}: chain of Gaussian model atoms, spacing 3.0 a.u., rows labeled by $N_{\rm at}$ and window}\\
8, s+p$_z$ & 16 & 1 & $6$ & $6.3$ & $6.9$ & —\,$^{\rm d}$ & $6.9$ & $3.0$ & $1.0$\\
8, s+p$_z$ & 16 & 32 & $6$ & —\,$^{\rm p}$ & \RpChSpFkEight & —\,$^{\rm d}$ & \RpChSpDavEight & \RpChSpMatchEight & \RpChSpRatioEight\\
8, all s,p & 32 & 1 & $10$ & $6.3$ & $6.9$ & —\,$^{\rm d}$ & $15.3$ & $\RvChAllMatchEight$ & $2.2$\\
8, all s,p & 32 & 32 & $10$ & —\,$^{\rm p}$ & \RpChAllFkEight & —\,$^{\rm d}$ & \RpChAllDavEight & \RpChAllMatchEight & \RpChAllRatioEight\\
16, s+p$_z$ & 32 & 1 & $6$ & $11.9$ & $14.0$ & —\,$^{\rm d}$ & $39.7$ & $17.2$ & $2.8$\\
16, s+p$_z$ & 32 & 32 & $6$ & —\,$^{\rm p}$ & \RpChSpFkSixteen & —\,$^{\rm d}$ & \RpChSpDavSixteen & \RpChSpMatchSixteen & \RpChSpRatioSixteen\\
16, all s,p & 64 & 1 & $10$ & $11.9$ & $14.0$ & —\,$^{\rm d}$ & $108$ & $\RvChAllMatchSixteen$ & $7.7$\\
16, all s,p & 64 & 32 & $10$ & —\,$^{\rm p}$ & \RpChAllFkSixteen & —\,$^{\rm d}$ & \RpChAllDavSixteen & \RpChAllMatchSixteen & \RpChAllRatioSixteen\\
32, s+p$_z$ & 64 & 1 & $6$ & $24.3$ & $34.0$ & —\,$^{\rm d}$ & $530$ & $93.6$ & $16$\\
32, s+p$_z$ & 64 & 32 & $6$ & —\,$^{\rm p}$ & \RpChSpFkThirtyTwo & —\,$^{\rm d}$ & \RpChSpDavThirtyTwo & \RpChSpMatchThirtyTwo & \RpChSpRatioThirtyTwo\\
32, all s,p & 128 & 1 & $10$ & $24.4$ & $34.2$ & —\,$^{\rm d}$ & $828$ & $\RvChAllMatchThirtyTwo$ & $24$\\
32, all s,p & 128 & 32 & $10$ & —\,$^{\rm p}$ & \RpChAllFkThirtyTwo & —\,$^{\rm d}$ & \RpChAllDavThirtyTwo & \RpChAllMatchThirtyTwo & \textbf{\RpChAllRatioThirtyTwo}\\
\hline
\end{tabular}
\end{ruledtabular}
\vspace{2pt}
{\scriptsize
\setlength{\parindent}{0pt}
\textit{d}: CME-SC is not computed for CHN: the marginal is multi-well there and the construction is not used.\par
\textit{f}: CME-SC for MOR is a single whole-system run on one core. It is not a per-(window, $P$) cell, and no ratio is formed with it.\par
\textit{l}: CME-SC returns the ground state only, so one run serves every window. It is charged as the $K=1$ slice stage (\RvNwGsScTslices\,s) plus the one-dimensional single-well marginal (\RvNwGsScTmarg\,s).\par
\textit{p}: CME-1 and CME-SC of NW and CHN were timed on one core only.\par
}
\end{table*}

\section{Formal cost and measured timings}\label{S-sec:cost}

\subsection{Formal cost}
All methods solve the same discrete problem: $N=n_\perp^2N_z$ unknowns on $n_\perp^2$ transverse points per slice
and $N_z$ slices, and $N_{\rm lev}$ levels. A single transverse application of $H_\perp(z_i)$ costs
$C_\perp=O(n_\perp^3)$, because the sine-DVR~\cite{Light85} kinetic matrices $T_x$ and $T_y$ are dense and act as
$T_xC+CT_y$. \CME{1} takes $m_\perp$ transverse iterations on each slice, at a cost of $O(N_zm_\perp C_\perp)$, and
then solves a single dense $N_z\times N_z$ marginal eigenproblem, $O(N_z^3)$, after building the overlaps in
$O(N_z^2n_\perp^2)$. \CME{K} keeps the $K$ lowest transverse modes, which multiplies the slice stage by $K$ and adds
an $O(N_z^2K^2n_\perp^2)$ assembly and an $O((KN_z)^3)$ diagonalization. In return, it delivers all $N_{\rm lev}$
levels with fewer than $K$ transverse quanta at once. \CME{SC} keeps the slice stage and replaces the eigenproblem
by one $O(N_z)$ quadrature per level. Preconditioned Davidson~\cite{Davidson75}, whose preconditioner is the inverse of a separable model of $V$
applied as three one-dimensional transforms, in contrast applies $H$ and this
preconditioner to $b\le N_{\rm lev}$ block columns per iteration, at a cost of $O(bN(n_\perp+N_z))$, plus $O(Nbm)$
for re-orthogonalization and $O(Nm^2{+}m^3)$ for the Rayleigh--Ritz step, where $m$ is the Krylov dimension. Hence,
at fixed $K$ the cost of \CME{K} is independent of $N_{\rm lev}$, whereas that of Davidson grows as $O(NN_{\rm lev}^2)$ for many levels. The chain length enters the slice stage only through $N_z\propto N_{\rm at}$,
i.e., linearly in the number of atoms.

\subsection{Measured scaling}
The formal powers describe what the implementation prescribes, and the measured times show what it delivers
(Table~\ref{tab:timing}, one core of a dedicated cluster node unless stated otherwise). In MOR, the total cost grows
as $N_{\rm lev}^{\RsevenScaleLevExpK}$ for \CME{K} and as $N_{\rm lev}^{\RsevenScaleLevExpD}$ for block Davidson
between $\RsevenScaleLevLo$ and $\RsevenScaleLevHi$ levels on one core, and as $N_{\rm lev}^{\RpMorExpFk}$ and
$N_{\rm lev}^{\RpMorExpDav}$ on 32 cores. Along $z$, \CME{1} scales as $N_z^{\RsevenScaleNzRange}$
on dedicated nodes and as $n_\perp^{\RsevenScaleWsnFnNp}$ on a shared workstation, where Davidson gives
$n_\perp^{\RsevenScaleWsnDpNp}$. In NW, between \RvNwWinThirty\ and \RvNwWinTwohundred\ levels, the time of \CME{K}
grows as $N_{\rm lev}^{\RvNwExpFk}$ and that of converged Davidson as $N_{\rm lev}^{\RvNwExpDav}$ on one core
($N_{\rm lev}^{\RpNwExpFk}$ and $N_{\rm lev}^{\RpNwExpDav}$ on 32 cores). In CHN, where both $N_z$ and the number of levels grow with $N_{\rm at}$, the time of
\CME{K} grows as $N_{\rm at}^{\RvChAllExpFk}$ and that of converged Davidson as $N_{\rm at}^{\RvChAllExpDav}$ for the
full s,p window ($N_{\rm at}^{\RvChSpExpFk}$ and $N_{\rm at}^{\RvChSpExpDav}$ for the s and $p_z$ levels) on one
core, and as $N_{\rm at}^{\RpChAllExpFk}$ and $N_{\rm at}^{\RpChAllExpDav}$ for the full window on 32 cores. \CME{K} is
dominated by its slice stage, which is linear in $N_z$, whereas Davidson follows the
$O(NN_{\rm lev}^2)\propto N_{\rm at}^3$ growth for many levels.

\subsection{Timings against converged Davidson}
For the \MLnLevels-level window of MOR, \CME{K} takes \RvMorWtwoFkOne\,s on one core, compared with
\RvMorWtwoDavOne\,s for DAV converged on the same grid, a factor of \RvMorWtwoRatioOne. On 32 cores, the times are
\RvMorWtwoFkThirtyTwo\,s and \RvMorWtwoDavThirtyTwo\,s, a factor of \RvMorWtwoRatioThirtyTwo, since the slices are
independent. For the \RsBandMorWoneN-level window, the factors are \RvMorWoneRatioOne\ and \RvMorWoneRatioThirtyTwo.
In CHN, \CME{K} is faster than the converged direct solver from $N_{\rm at}=16$ on, by \RvChSpRatioSixteen\ for the s
and $p_z$ levels and \RvChAllRatioSixteen\ for all s and p levels, and for $N_{\rm at}=\RvChNatMax$ by
\RvChSpRatioThirtyTwo\ and \RvChAllRatioThirtyTwo\ (\RvChAllFkThirtyTwo\,s against \RvChAllDavThirtyTwo\,s for
\RvChAllNlevMax\ levels). For eight atoms, the s and $p_z$ levels cost the same with both methods. In NW, \CME{K} takes
\RvNwFkThirty, \RvNwFkNinety, and \RvNwFkTwohundred\,s for \RvNwWinThirty, \RvNwWinNinety, and \RvNwWinTwohundred\
levels, compared with \RvNwDavThirty, \RvNwDavNinety, and \RvNwDavTwohundred\,s for converged DAV, i.e., factors of
\RvNwRatioThirty, \RvNwRatioNinety, and \RvNwRatioTwohundred. On 32 cores, \CME{K} takes \RpNwFkTwohundred\,s
against \RpNwDavTwohundred\,s for the \RvNwWinTwohundred\ NW levels, a factor of \RpNwRatioTwohundred, and
\RpChAllFkThirtyTwo\,s against \RpChAllDavThirtyTwo\,s for all s and p levels of the \RvChNatMax-atom chain, a
factor of \RpChAllRatioThirtyTwo. These factors exceed the one-core ones because the slices of \CME{K} are
independent, whereas the column-by-column re-orthogonalization of each new Davidson block remains sequential.

\subsection{Timings at equal accuracy}
Davidson converged to a residual of $10^{-8}$ is far more accurate than \CME{K}. We therefore also compare with DAV
stopped at an error matched to \CME{K}, i.e., at the loosest residual tolerance whose levels meet the target. Against
DAV stopped as soon as its levels meet $10^{-3}$\,a.u., the CHN factors are \RvChSpMatchRatioEight,
\RvChSpMatchRatioSixteen, and \RvChSpMatchRatioThirtyTwo\ for 8, 16, and 32 atoms, so that for eight atoms the
stopped Davidson run is faster than \CME{K}. For MOR, the matched factors are \RvMorWoneMatchRatioOne\ and
\RvMorWtwoMatchRatioOne\ for the \RsBandMorWoneN- and \MLnLevels-level windows on one core and
\RvMorWoneMatchRatioThirtyTwo\ and \RvMorWtwoMatchRatioThirtyTwo\ on 32 cores. In NW, against DAV stopped at the error
of \CME{K}, the factors are \RvNwMatchRatioThirty\ and \RvNwMatchRatioNinety\ for \RvNwWinThirty\ and \RvNwWinNinety\
levels, so a narrow window offers no gain. At equal accuracy, the gain is thus smaller, but it grows with the number
of levels in the same way as against converged Davidson.

\paragraph*{Data availability.}
The data that support the findings of the Letter and of this Supplemental Material are openly
available~\cite{CMEdata}.

\bibliography{references}